\documentclass[
  aps,
  prl,
  reprint,
  amsmath,
  amssymb,
  footinbib,
  longbibliography,
  superscriptaddress
]{revtex4-2}

\usepackage{bm}
\usepackage{mathtools}
\usepackage[dvipsnames]{xcolor}
\usepackage{graphicx}
\usepackage{slashed}

\usepackage[bookmarksnumbered=true,bookmarksopen=true]{hyperref}
 \hypersetup{colorlinks,%
             linkcolor=NavyBlue, %
             citecolor=PineGreen, %
             urlcolor=PineGreen}

\graphicspath{{fig/}}

\def\bge{\begin{equation}}
\def\ede{\end{equation}}
\def\bga{\begin{aligned}}
\def\eda{\end{aligned}}
\def\bgb{\begin{bmatrix}}
\def\edb{\end{bmatrix}}
\def\bgp{\begin{pmatrix}}
\def\edp{\end{pmatrix}}
\def\bgm{\begin{matrix}}
\def\edm{\end{matrix}}
\def\bgs{\begin{subequations}}
\def\eds{\end{subequations}}
\newcommand{\order}[1]{\mathcal{O}({#1})}
\def\di{{\mathrm{d}}}

\newcommand{\n}{\nonumber}

\def\mc{\mathcal}

\def\pd{\partial}

\def\la{\langle}\def\ra{\rangle}

\def\tr{\mathrm{\,tr\,}}

\def\to{\rightarrow}

\def\ii{\mathrm{i}}

\def\be{\beta}
\def\ga{\gamma}
\def\de{\delta}
\def\ep{\epsilon}
\def\ka{\kappa}
\def\lam{\lambda}

\def\si{\sigma}

\def\aa{\mathsf{a}}

\def\Re{\mathrm{Re}\,}
\def\Im{\mathrm{Im}\,}

\newcommand{\wt}[1]{\mkern 2mu \widetilde{\mkern -2mu #1 \mkern -2mu}\mkern 2mu}
\newcommand{\wh}[1]{\mkern 2mu \widehat{\mkern-2mu#1\mkern-2mu}\mkern 2mu}

\begin{document}
\hbadness=10000

\title{Cosmological Collider Search for Heavy Fermions with Chemical Potential}

\author{Haoyuan Liu}
\email{liuhy23@mails.tsinghua.edu.cn}
\affiliation{Department of Physics, Tsinghua University, Beijing 100084, China}
\affiliation{Department of Physics, University of Chicago, Chicago, IL 60637, USA}

\author{Lian-Tao Wang}
\email{liantaow@uchicago.edu}
\affiliation{Department of Physics, University of Chicago, Chicago, IL 60637, USA}

\author{Zhong-Zhi Xianyu}
\email{zxianyu@tsinghua.edu.cn}
\affiliation{Department of Physics, Tsinghua University, Beijing 100084, China}

\author{Jiaju Zang}
\email{zangjj24@mails.tsinghua.edu.cn}
\affiliation{Department of Physics, Tsinghua University, Beijing 100084, China}

\author{Yi-Ming Zhong}
\email{yiming.zhong@cityu.edu.hk}
\affiliation{Department of Physics, City University of Hong Kong, Kowloon, Hong Kong SAR, China} 

\begin{abstract}

Fermion production with chemical potential enhancement is one of the few known mechanisms that can naturally generate large cosmological collider signals in single-field slow-roll inflation. We consider a minimal model realization where Dirac fermions acquire a chemical potential through their axial-current couplings to the rolling inflaton. We compute for the first time the full shape of the bispectrum mediated by the fermion triangle loop for a wide range of parameters, and use the results to perform the first search for the signal with the latest Planck data. 

\end{abstract}

\maketitle

\noindent\textbf{\textit{Introduction.---}} 
Cosmic inflation is widely accepted as a natural explanation for the origin of observed large-scale nonuniformity of our universe. The fast expansion during inflation is characterized by the Hubble parameter $H$ which may be among the highest energies we can probe in nature. Theoretical arguments and observational constraints suggest $H\sim\order{10^{13}}\,$GeV \cite{Planck:2018jri,BICEP:2021xfz}, giving us an opportunity to study fundamental physics at energies far beyond terrestrial experiments. 

A concrete realization of this idea is the so-called cosmological collider (CC) physics, of which a major goal is to probe heavy particles and interactions at the inflation scale from correlation functions of primordial perturbations, also known as cosmological correlators~\cite{Chen:2009zp,Noumi:2012vr,Arkani-Hamed:2015bza,Chen:2009we,Baumann:2011nk}. Typically, heavy particles manifest themselves as logarithmic oscillations in the squeezed limit of cosmological correlators, called CC signals, whose shape and frequency encode many physical properties of the particles and their interactions~\cite{Chen:2015lza,Lee:2016vti,Qin:2022lva,Aoki:2020zbj}. Particle model building~\cite{Chen:2016uwp,Kumar:2018jxz,Hook:2019zxa,Lu:2019tjj,Kumar:2019ebj,Wang:2020ioa,Cui:2021iie,Bodas:2024hih,Sundrum:2026ghf} and searches for CC signals in Cosmic Microwave Background (CMB) and large-scale structure (LSS) data~\cite{Cabass:2024wob,Sohn:2024xzd,Suman:2025tpv,Suman:2025vuf,Kumar:2026ogn,Kumar:2026dih,Philcox:2026tjj,Green:2026yev} have been actively pursued in recent years.

In various beyond-Standard-Model new physics including heavy neutrinos and leptogenesis, heavy fermions are ubiquitous, and many of them have masses close to $H$~\cite{Chen:2018xck,Cui:2021iie,You:2026xoq}. Also, light fermions, including SM fermions, may get large mass corrections during inflation and thus behave effectively as heavy fermions~\cite{Chen:2016nrs,Chen:2016hrz,Hook:2019vcn,Kumar:2017ecc,Hook:2019zxa,Lu:2019tjj}. It is thus natural to look for the CC signatures of heavy fermions. However, fermions enter correlators through loops and their signals suffer at least from the usual loop suppression.

Nevertheless, scenarios with prominent fermionic CC signals have been identified in past years~\cite{Chen:2018xck,Wang:2019gbi,Tong:2023krn,Aoki:2026olh}, and a particularly well-motivated one is to source the chiral current $J^{\mu}_5$ of the fermion by the rolling inflaton $\phi$ through an axion-type coupling $(\pd_\mu\phi)J^{\mu}_5$. An axion-inflaton is naturally endowed with an approximate symmetry that naturally explains the near scale invariance of the observed power spectrum~\cite{Pajer:2013fsa,Silverstein:2008sg,McAllister:2008hb}. More interestingly, the rolling inflaton provides a chemical potential for the fermion through the above coupling and thereby greatly enhances the fermion production rate, so that the fermionic CC signals could be observably large even when they are from loop processes~\cite{Adshead:2018oaa,Chen:2018xck,Hook:2019vcn,Wang:2019gbi}. 

However, cosmological correlators with a fermion loop and chemical potential are very difficult to compute. No complete and reliable computation of the full bispectrum (3-point function) with a fermion triangle loop has been done in any form, despite various recent progress on cosmological correlators~\cite{Arkani-Hamed:2018kmz,Wang:2021qez,Qin:2022fbv,Xianyu:2022jwk,Liu:2024str,Liu:2026jzn,Borinsky:2026roj,Qin:2026yuo,Aoki:2026vbc,Han:2026dns,Song:2026zfo,McCune:2026vqb,McCune:2026mem}. Without a full-shape computation, it is hopeless to reliably search for fermionic CC signals or to put constraints on parameter space with real data.

In this Letter, we perform the first full-shape computation of the primordial bispectrum with a fermion-triangle exchange. We take a minimal model of a heavy Dirac fermion which couples to the inflaton through the axial current and thereby acquires a chemical potential during inflation. The mass $m$ and the chemical potential $\lam$ are the only two free parameters of the model. We compute the bispectrum for a wide range of $(m,\lam)$ with a decent balance between evaluation speed and precision. We then use the obtained full shapes to perform the first real-data CC search for this model. 

Below, we take the rigid dS metric $\di s^2=a^{2}(\tau)(-\di\tau^2+\di\bm x^2)$ to approximately describe the inflationary spacetime, where the scale factor $a(\tau)=-1/(H\tau)$, the conformal time $\tau\in(-\infty,0)$, and the Hubble parameter $H$ is usually set to 1.

\noindent\textbf{\textit{The model.---}} We take a generic single-field inflation model with an inflaton $\phi$ which has a slowly rolling background $\phi_0(t)=\phi_*+\dot\phi_0t$ when large-scale modes exit the horizon. In the perturbative regime considered in this work, the rolling speed $\dot\phi_0$ is approximately constant and is related to the measured scalar power spectrum $P_\zeta\simeq 2\times 10^{-9}$ via $\dot\phi_0\simeq H^2/(2\pi P_\zeta^{1/2})\simeq (60H)^2$. 

Then, we consider a Dirac fermion $\Psi$ of mass $m$ coupled to the inflaton gradient via its axial current:
\begin{align}
 S_\Psi=\int\!\di^4x\sqrt{-g}\left[\ii\bar\Psi\slashed\nabla\Psi-m\bar\Psi\Psi
 +\frac{\partial_\mu\phi}{f}\bar\Psi\gamma^\mu\gamma_5\Psi\right].\label{eq_action}
\end{align}
Here, the last term represents the lowest dimensional coupling to a pseudoscalar $\phi$ with a shift symmetry and so is naturally realized in an axion inflation model with $f$ the axion decay constant. Evaluating this action with the dS metric and the inflaton background $\phi_0(t)$, and also using the canonically normalized fermion $\psi\equiv a^{3/2}\Psi$, we have:
\bge
  S_\Psi\supset\int\di\tau\di^3x\,\Big[\ii\bar\psi\slashed\pd\psi-am\bar\psi\psi+\lam a\psi^\dag \ga_5\psi\Big],
\ede
where the last term is the helicity-weighted fermion number and thus its coefficient $\lam\equiv \dot\phi_0/f$ is a chemical potential. To ensure perturbative control of this model, we conservatively take $f\gtrsim\dot\phi_0^{1/2}$ so that $\lam\lesssim 60$. 

Intuitively, the chemical potential opens a new channel for fermion production through the inflaton rolling $\dot\phi_0$. Given that $\dot\phi_0^{1/2}\simeq 60H$, the production can be very effective for one helicity component and effectively relieve the usual Boltzmann suppression factor $e^{-\pi m}$~\cite{Adshead:2015kza,Chen:2018xck,Wang:2019gbi,Sou:2021juh}. Technically, a closer look at the dispersion relation of the fermion reveals that the chemical potential shifts the effective mass $m\to \mu=\sqrt{m^2+\lam^2}$ as well as the physical momentum $k_\text{ph}\to k_\text{ph}(t)\pm \lam$. Thus, the time dependence of $k_\text{ph}(t)=k/a(t)$ of a comoving mode from cosmic expansion brings a genuine modification to the time evolution and effectively modifies the Boltzmann factor to $e^{\pm\pi\lam-\pi\mu}$. From this, we see that the exponential suppression is relieved for $m\gg 1$ as long as $\lam\sim m^2$, at which point $e^{\pi\lam-\pi\mu}\sim e^{-\pi m^2/(2\lam)}\sim\order{1}$.   

The above intuitive picture is made rigorous by directly solving the fermion's mode function of $\psi_{\bm k}$, which is decomposed into creation/annihilation operators $(a,b^\dag)$ as usual, $\psi_{\bm k}(\tau)=\sum_h\big[U_h({\bm{k}},\tau)a_{{\bm{k}},h}
 +V_h({\bm{k}},\tau)b^\dagger_{-{\bm{k}},h}\big]$. Here $h=\pm$ denotes two helicities and the two spinor modes can be further written in terms of helicity eigen-spinors $\xi_h$ as $U_h=(u_h(-k\tau)\xi_h,v_h(-k\tau)\xi_h)^\intercal$ and $V_h=(-v_h^*(-k\tau)\xi_h,u_h^*(-k\tau)\xi_h)^\intercal$. Then, the fermion's equation of motion plus the Bunch-Davies initial condition fix the scalar mode solutions $(u_h,v_h)$ to be
\begin{align}
 \bgp u_{+}(z)\\ v_{+}(z)\edp&=\frac{e^{\pi\lambda/2}}{\sqrt{2z}}
 \begin{pmatrix}m \text{W}_{-1/2-\ii\lambda,\ii\mu}(-2\ii z)\\
 \ii \text{W}_{1/2-\ii\lambda,\ii\mu}(-2\ii z)\end{pmatrix},
\label{eq_whittaker}
\end{align}
and $(v_-,u_-)$ are obtained from $(u_+,v_+)$ by $\lam\to-\lam$. 
The time dependence encoded in the Whittaker function $\text{W}_{\ka,\mu}(z)$ then shows precisely how chemical potential affects mode evolution and enhances the fermion production \cite{Adshead:2015kza,Chen:2018xck,Wang:2019gbi,Sou:2021juh}.

\begin{figure}
\includegraphics[width=0.35\textwidth]{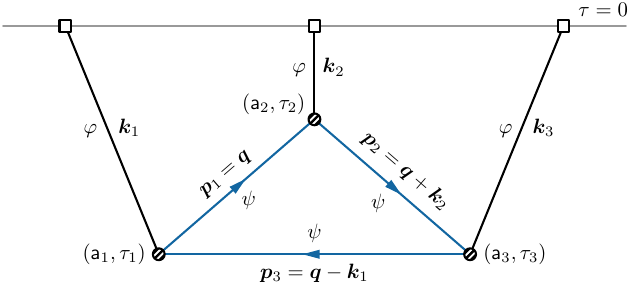}
\caption{The fermion triangle loop contribution to the scalar bispectrum.}
\label{fig_triangle}
\end{figure}

\noindent\textbf{\textit{Fermion triangle loop.---}} The enhanced fermion production leaves a detectable signature in the bispectrum of primordial curvature perturbation $\zeta$, which is related to the inflaton fluctuation $\varphi\equiv \phi-\phi_0$ via $\varphi=-\dot\phi_0\zeta$. Using $\varphi$, we can parameterize the three-point function of $\varphi$ as:
\begin{align}
 \langle\varphi_{{\bm{k}}_1}\varphi_{{\bm{k}}_2}\varphi_{{\bm{k}}_3}\rangle'
 =\frac{F(k_1,k_2,k_3)}{8f^3(k_1k_2k_3)^2},
 \label{eq_bispectrum}
\end{align}
where $\la\cdots\ra'$ means the momentum-conserving $\de$-function removed, and $F$ is a dimensionless function that depends only on momentum ratios. The leading contribution to $F$ from fermions is the triangle diagram in Fig.\;\ref{fig_triangle}, where the interactions between $\varphi$ and $\psi$ are derived from the original action (\ref{eq_action}):
\begin{align}
 S_{{\rm{int}}}=\frac1f\int\!\di\tau\di^3{\bm{x}}\,
 \Big[\varphi'\psi^\dagger\gamma_5\psi+
 (\partial_i\varphi)\psi^\dagger\gamma^0\gamma^i\gamma_5\psi\Big].
\label{eq_vertex_action}
\end{align}
Using the Schwinger-Keldysh (SK) diagrammatic rules~\cite{Chen:2017ryl,Weinberg:2005vy}, this diagram can be computed by the following integral:
\begin{align}
 F=\frac{1}{k_1k_2k_3}\int\frac{\di^3{\bm{q}}}{(2\pi)^3}\,\mc T(\bm k_1,\bm k_2,\bm k_3;\bm q).\label{eq_loop}
\end{align}
Here we spelled out the loop integral over the 3-momentum $\bm q$, and the remaining object $\mathcal{T}$ is a three-fold time integral:
\begin{align}
\mc T= -2\sum_{\{{\aa}_i\}}
 \int\! \prod_{i=1}^3\!\big[ \di\tau_i\,\ii {\aa}_i\big]\tr(\Gamma_1S_{12} \Gamma_2 S_{23}\Gamma_3S_{31}),
\label{eq_sk}
\end{align} 
where the factor $-2$ accounts for fermionic statistics and two independent Wick contractions, the summation range of each SK index reads $\aa_i=\pm$ ($i=1,2,3$), and the integral range is $\tau_i\in(-\infty,0)$. The ``vertex'' function $\Gamma_i$ includes interactions at $\tau_i$ \emph{and} the corresponding boundary propagator $G_{\aa}(k;0,\tau)=\frac{1}{2k^3}g_{\aa}(k,\tau)$ of inflaton $\varphi$ with $g_{\aa}(k,\tau)\equiv(1-\ii {\aa} k\tau)e^{\ii {\aa} k\tau}$. Then, from (\ref{eq_vertex_action}) we get
\begin{align}
 \Gamma_i&=\gamma_5\partial_{\tau_i} g_{\aa_i}(k_i,\tau_i)
 -\ii\gamma^0{\bm{\gamma}}\cdot{\bm{k}_i}\,\gamma_5g_{\aa_i}(k_i,\tau_i).
 \label{eq_vertex}
\end{align}
The bulk propagator of fermions connecting $\tau_i$ and $\tau_j$ is abbreviated as $S_{ij}$. It is constructed with fermion modes $(U_h,V_h)$ and the time-ordering function $\theta(\tau_i-\tau_j)$ in a standard way as detailed in the End Matter.

Our numerical implementation of $F$ in (\ref{eq_loop}) is a three-step procedure, including spinor reduction of the integrand, performing the time integral $\mathcal{T}$ and finally the loop integral. We give the details in the end matter and outline the main steps here. Curiously, the current 1-loop process is UV finite and is not subject to any renormalization ambiguity, so that the numerical implementation is conceptually straightforward. In short, the loop integral is superficially linearly divergent in the UV. The would-be linear divergence is of $\order{m^0}$ and thus must agree with the corresponding flat-space loop integral in the massless limit, which is precisely zero due to three $\ga^5$ insertions in the trace; The would-be logarithmic divergence at $\order{m}$ also vanishes since the loop integral is an even function of $m$. 

The spinor reduction consists of finishing the spinor trace and separating the different  time nesting structures. The three SK indices $\aa_i=\pm$ take 8 combinations. Simultaneously flipping all indices $\aa_i\to-\aa_i$ amounts to complex conjugation and therefore we can fix $\aa_1=+$. Then, the all-nest combination $(\aa_1,\aa_2,\aa_3)=(+,+,+)$, which compares all time variables, gives rise to 6 distinct regions according to $\tau_C<\tau_B<\tau_A$ with $(A,B,C)$ being any permutation of $(1,2,3)$. Likewise, the $(+,+,-)$, $(+,-,+)$, and $(+,-,-)$ configurations, which compare only two time variables, give $2\times 3=6$ regions, and there are altogether $6+6=12$ time-ordering structures. For each of the 12 time orderings, the spinor trace can then be worked out as usual. 

The reduction produces a set of scalar time integrals that can be organized as standard nested integrals of single, double, and triple layers. It is known that these integrals can be converted to a set of ordinary differential equations, and the time integrals can be found by solving these equations. The boundary condition is provided by a series expansion of the time integral in the late-time limit, which is easily obtained. Also, to boost the numerical convergence, we perform an incomplete Wick rotation, deforming the contour into the complex plane with optimized directions~\cite{Wang:2021qez}.

We then send the result of time integral $\mathcal{T}$ for loop integral as in (\ref{eq_loop}). Although no divergences are expected, the loop integrand does exhibit fast oscillations in certain momentum regions that hamper a fast integration. We thus separate the momentum space into 4 distinct regions which correspond to one loop line soft, two lines simultaneously soft, all lines hard, and the intermediate case. We apply different strategies in each region to optimize the numerical evaluation as described in the end matter. Altogether, the loop integral yields a finite function $F$.

\begin{figure}
\includegraphics[width=\columnwidth]{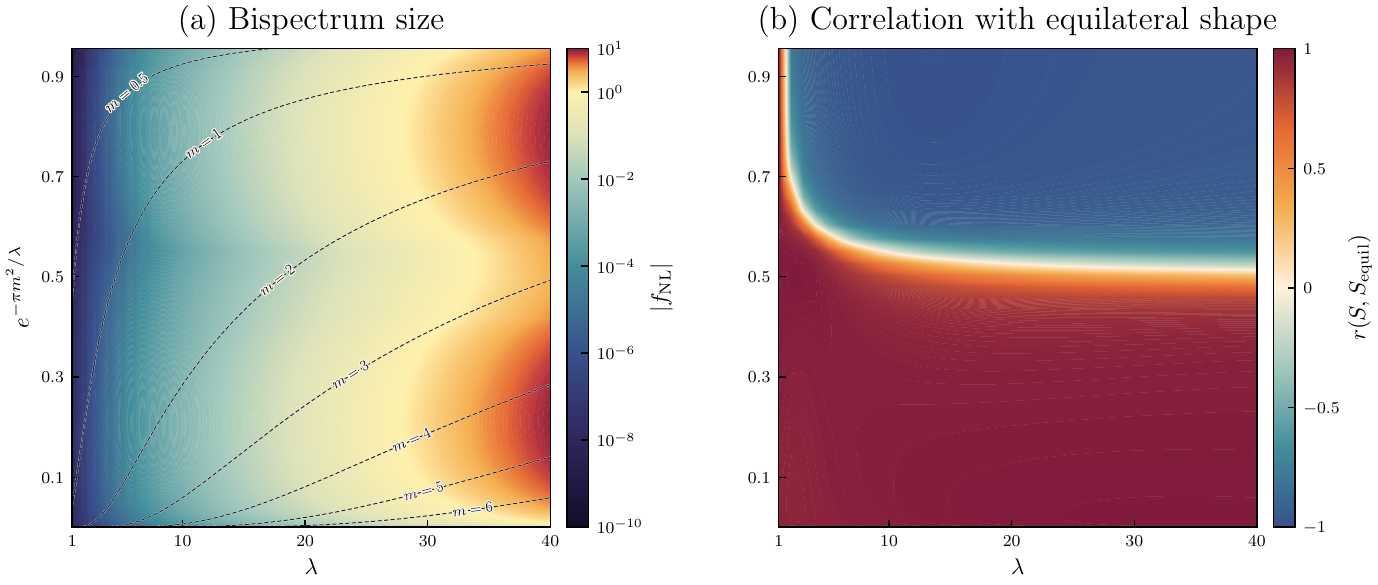}
\caption{The size $f_\text{NL}$  (left) and the correlation with equilateral shape (right) of the bispectrum from the fermion triangle as functions of the chemical potential $\lam$ and the mass $m$.
The vertical axis is chosen to be $e^{-\pi m^2/\lambda}$ to highlight the fact that $f_\text{NL}$ depends on $m$ largely through this combination.
In the left panel, the double peaks for large $\lam$ arises because the overall $f_\text{NL}$ is proportional to the Wick contraction of three insertions of fermion number operator, yielding $n(1-n)(1-2n)$ where $n\sim e^{-\pi m^2/\lam}$ is the mean occupation number of fermions at large $\lam$. 
The right panel shows that, at large $\lambda$, the correlation with the equilateral template changes from strongly positive to strongly negative as $e^{-\pi m^2/\lambda}$ increases, passing through a narrow band of nearly zero overlap.
}
\label{fig_fnl}
\end{figure}

\noindent\textbf{\textit{Bispectrum size and shape.---}} We follow the procedure outlined above to numerically compute the triangle integral $F$ for physical kinematics and for a range of choices of $(m,\lam)$. Since $F$ is scale invariant, namely $F(k_1,k_2,k_3)=F(1,x,y)$ with $x\equiv k_2/k_1$ and $y\equiv k_3/k_1$, without loss of generality, we take $k_1\geq k_2\geq k_3$ so that, together with the triangle inequality, the physical region can be chosen as $1/2\leq x\leq 1$ and $1-x\leq y\leq x$. For numerical implementation, we also impose a cutoff in the squeezeness, $y\geq y_\text{min}\simeq 10^{-3}$. 

The bispectrum is conventionally presented with a dimensionless size $f_\text{NL}$ and a properly normalized shape function $S$. The generally irregular shapes of the bispectrum let us normalize $S$ by its magnitude maximum, namely $S\equiv F/F_\text{max}$ with $F_\text{max}\equiv \mathop{\text{max}}\limits_{x,y}|F(1,x,y)|$. Correspondingly, we define $f_\text{NL}$ following the usual convention~\cite{Fergusson:2008ra,Planck:2019kim}: 
\begin{align}
  \langle\zeta_{{\bm k}_1}\zeta_{{\bm k}_2}
 \zeta_{{\bm k}_3}\rangle' 
 =\frac{18}{5}\frac{(2\pi^2P_\zeta)^2}
 {(k_1k_2k_3)^2}f_{\mathrm{NL}}S(k_1,k_2,k_3),
 \label{eq_obs_shape}
\end{align}
Then, using $\varphi_{\bm k}=-\dot\phi_0\zeta_{\bm k}=-\lam f\zeta_{\bm k}$ and (\ref{eq_bispectrum}), we get $f_\text{NL}=- 5 F_{\max}/(576\pi^4\lambda^3f^6P_\zeta^2)$.

With the procedure outlined above, we compute the bispectrum size $f_\text{NL}$ and the shape function $S$ for all physical kinematics with $\lam\in[1,40]$ and $e^{-\pi m^2/\lam}\in[10^{-3},0.95]$. With optimizations in numerical strategies, the bispectrum is computed for a single momentum configuration to percent-level accuracy or better in seconds ($\lambda=1$) to minutes ($\lambda=40$) of CPU time, and the accuracy can be improved at a moderate extra cost. 

\begin{figure}
\includegraphics[width=0.5\textwidth]{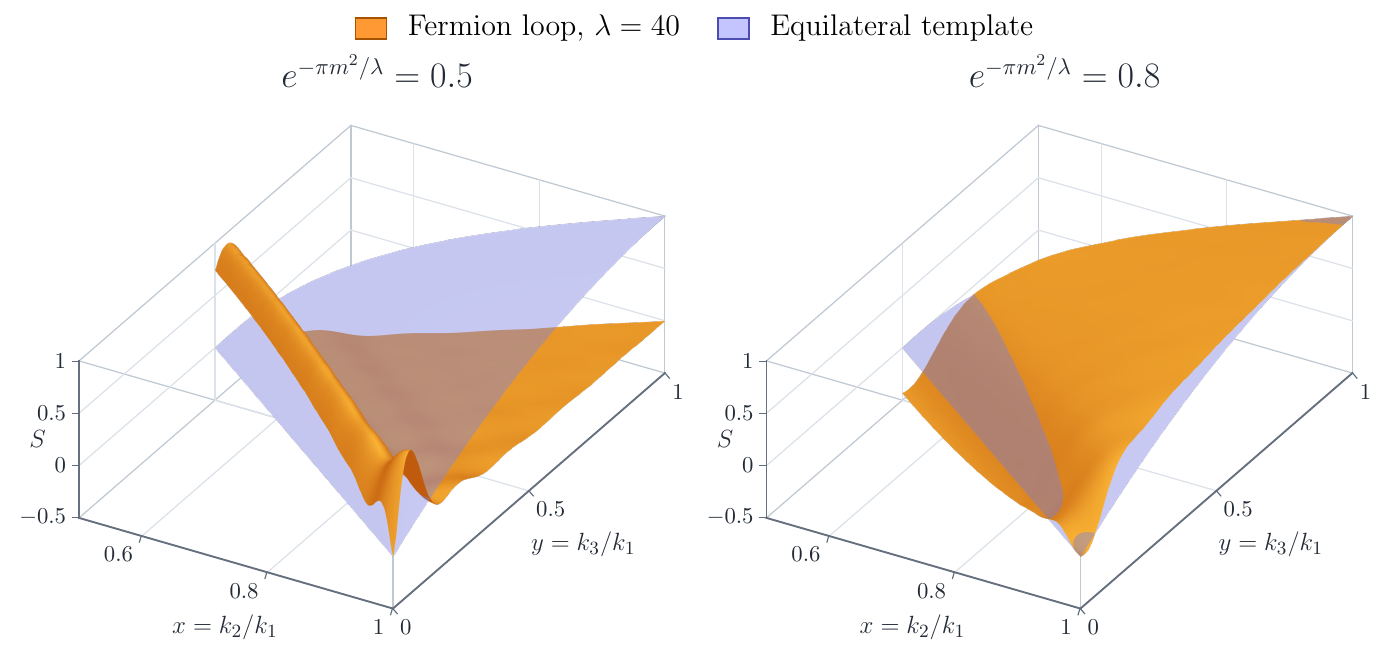}
\caption{Two bispectrum shapes $S(1,x,y)$ from the fermion triangle process (orange), with chemical potential $\lam=40$ and mass $m\simeq 3.0$ (left) and $m\simeq 1.7$ (right), compared with the standard equilateral shape (light purple). Both cases deviate significantly from the equilateral template, even away from the squeezed limit. These differences strongly motivate a search using the full fermion-loop bispectrum.}
\label{fig_shapes}
\end{figure}
We show the bispectrum size $f_\text{NL}$ as a function of the only two model parameters $(m,\lam)$ in the left panel of Fig.\;\ref{fig_fnl}. The enhancement from large chemical potential is evident. For each fixed $\lam$, the bispectrum is maximized when $e^{-\pi m^2/\lam}$ takes $\order{1}$ values. While this parametric dependence agrees with semi-quantitative estimates in the literature~\cite{Chen:2018xck,Wang:2019gbi}, we do observe an interesting double-peak structure at $e^{-\pi m^2/\lam}\simeq 0.21$ and 0.79. 

The shape function $S(1,x,y)$ is also parametrized by $m$ and $\lam$. For small $\lam$ and large $m$, $S$ approaches the standard equilateral shape as expected. However, for a range of $(m,\lam)$, we observe dramatic deviation from any conventionally studied shapes (local, equilateral, orthogonal)~\cite{Babich:2004gb,Fergusson:2008ra,Planck:2019kim}, where the shapes exhibit significant oscillating features even in the nonsqueezed region. As a representative example, we show the correlation $r(S,S_\text{equil})$, namely the normalized Fisher inner product, between the fermion-triangle shapes and the standard equilateral shape $S_\text{equil}$ in the right panel of Fig.\;\ref{fig_fnl}, which is evaluated with CMB-BEST.
We also give two representative shapes in Fig.\;\ref{fig_shapes} for a fixed chemical potential and two masses. These two points sit respectively at the trough and the upper peak for $\lam=40$ in Fig.\;\ref{fig_fnl} with $|f_\text{NL}|\geq 1$ in both cases. 

\begin{figure}\hspace*{-.2cm}%
\includegraphics[width=0.5\textwidth]{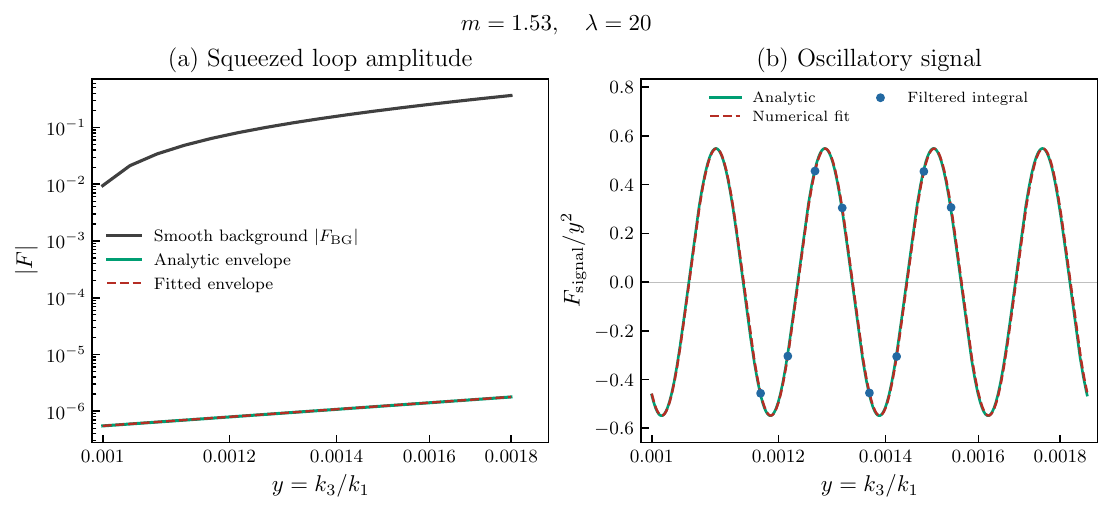}
\caption{The squeezed limit of the shape function $F$. The left panel shows the sizes of the smooth background and the oscillatory signal as functions of the momentum ratio $k_3/k_1$, and the right panel compares the numerical and the analytic computations of the signal, where the numerical points are extracted with a high-pass background-removal filter.
}
\label{fig_squeezed}
\end{figure}
The squeezed limit is of special interest where the oscillatory CC signal is cleanest~\cite{Tong:2021wai,Qin:2023bjk,Qin:2023nhv}:
\bge
  F(1,1,y)\simeq F_\text{BG}(y)+2\,\text{Re}\,\big[A_+y^{2\ii\mu+2}\big],~~(y\ll 1)
\ede
where $F_\text{BG}$ is the smooth background and the second term gives rise to CC signals with frequency $2\mu=2\sqrt{m^2+\lam^2}$. The coefficient $A_+=A_+(m,\lam)$ can be computed analytically or numerically, recently done in \cite{Song:2026zfo,McCune:2026mem}. 

It was known \cite{Wang:2021qez,Xianyu:2022jwk} that the 1-loop CC signal in the bispectrum is always buried under a parametrically larger smooth background in the squeezed limit, as shown in the left panel of Fig.\;\ref{fig_squeezed}. To see the oscillations in $F_\text{signal}\simeq 2\text{Re}[A_+y^{2\ii\mu+2}]$, we thus need to numerically filter the signal out from a much larger background~\cite{Wang:2021qez}, which demands a rather high numerical precision. We push the numerical precision as required to compute the values of 8 points, with which we use the oscillatory ansatz $2\text{Re}[A_+y^{2\ii\mu+2}]$ to get the numerically fit curve, as shown in the right panel of Fig.\;\ref{fig_squeezed}. 

\noindent\textbf{\textit{Data analysis and constraints.---}} The smallness of squeezed CC signals means that they may be useful only for precision measurement in the very far future. With currently available CMB data from Planck, it is important to make use of all kinematic regions and search for the full shapes. 

\begin{figure} 
\includegraphics[width=0.46\textwidth]{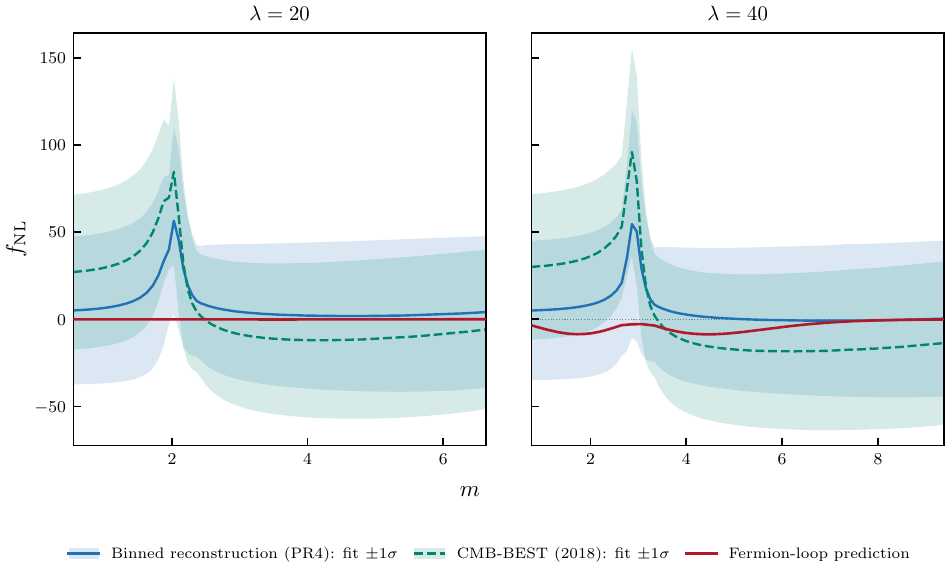}
\caption{The best-fit $f_\mathrm{NL}$ with $1\sigma$ bands for the fermion-triangle shape using binned reconstruction (Planck PR4, blue) and CMB-BEST (Planck 2018, green dashed), compared with the model prediction (red). The fitted amplitudes show local upward fluctuations near $m\simeq2$ for $\lambda=20$ and $m\simeq3$ for $\lambda=40$, neither of which is significant. Both scans remain compatible with the single-fermion prediction.
}
\label{fig_limits}
\end{figure}

We perform the full-shape analysis with Planck data, using both the binned reconstruction of the primordial bispectrum shape from Planck PR4 \cite{Philcox:2026njr} and the CMB-BEST analysis of Planck 2018 data \cite{Sohn:2023fte,Sohn:2024xzd}. For this search, we take a few values of chemical potential $\lam$ and scan a range of values of mass $m$ for each $\lam$. Fig.\;\ref{fig_limits} shows two representative results with $\lam=20$ and $\lam=40$, and more results will be presented in the companion work. The two CMB analyses yield slightly different limits but are compatible with each other within 1$\si$. Overall, we do not observe significant excesses. Our minimal model with small to mildly large chemical potential $(0<\lam< 40)$ and order-Hubble fermion mass ($0<m<10$) remains compatible with the current CMB data, showing the importance of  improving the sensitivity of $f_\text{NL}$ from future observations~\cite{Meerburg:2019qqi}. Thanks to the chemical potential enhancement, the required sensitivity improvement is mild. For instance, when $\lam=40$, the largest bispectrum amplitude $|f_\text{NL}|\sim 10$, while the current observational uncertainties are around 40, showing that the data will be constraining enough to exclude certain parameter space by improving the sensitivity by a factor of a few. Meanwhile, in realistic models, fermions typically carry flavor or color degrees of freedom, so that the resulting $f_\text{NL}$ is to be enhanced by the flavor/color number, although the perturbativity in this case needs further checks. Thus, for models with fermions with several internal degrees of freedom, our result shows that current CMB data can already put meaningful constraints on the parameter space, which will be elaborated in the companion work. Ongoing and upcoming LSS surveys, such as SPHEREx~\cite{SPHEREx:2014bgr},
Euclid~\cite{Euclid:2024yrr}, and Roman~\cite{Spergel:2015sza}, will access far
more modes than the CMB and could supply the required gain in sensitivity through
the galaxy bispectrum or trispectrum~\cite{Meerburg:2016zdz,Meerburg:2019qqi,Goldstein:2024bky}.

\noindent\textbf{\textit{Discussions.---}} 
A decade after its inception, CC physics has entered an era when models and data can directly meet each other, thanks to many exciting developments in model building, amplitude computation, and data analysis.

Previous studies have identified fermions with chemical potential as promising targets for CC searches. In this work, we performed the first complete computation of the bispectrum from the simplest model realization with a wide range of model parameters and found a variety of new shapes. We also conduct the first search for these shapes in CMB data with two pipelines.

Our result is a solid demonstration that the 1-loop process can lead to brand new shapes that deviate significantly from conventional shapes (local, equilateral, orthogonal) with rather large size. While the squeezed-limit oscillation remains subdominant, the full shapes already exhibit distinct new features as a combination of CC signal and background in the nonsqueezed region. 

As previous studies suggested, the chemical potential enhancement is most prominent when $\lam$ reaches its largest possible values, which is around $\lam\simeq 60$ or even a little larger~\cite{Wang:2019gbi}. In this work, we take $\lam\leq 40$ as a first step, which already leads to $|f_\text{NL}|\lesssim\order{10}$. It will be interesting to explore larger chemical potentials, where we may need to consider new strategies for numerical evaluation and nonperturbative corrections to the power spectrum. We leave these interesting topics for future work.

\begin{acknowledgments}
\noindent\textbf{\textit{Acknowledgments.---}}
We thank Davide Racco for initial collaboration and Zhehan Qin for useful discussions. 
HL, ZX, and JZ are supported by NSFC under Grants No.\ 12275146, No.\ 12247103, No.\ 12521007, and the Dushi Program of Tsinghua University. LTW is supported by the Department of Energy grant DE-SC0009924. YZ is supported by the GRF Grants No.~11302824, No.~11310925, and the France/Hong Kong
Joint Research Scheme~F-CityU106/25 from the Research Grants Council, University Grants Committee, and the Grant No.~9610645 from the City University of Hong Kong. \\
\noindent\textbf{\textit{AI Use Disclosure.---}} ChatGPT (OpenAI, GPT-5.6 Sol and GPT-6 Astra) and Claude (Anthropic, Opus 5.5 and Fable 5.2) were used to assist with the analysis and code implementation. The authors checked their output and take full responsibility for the content of this Letter.

\end{acknowledgments}

\bibliographystyle{utphys}
\bibliography{CosmoCollider}

\providecommand{\href}[2]{#2}\begingroup\raggedright\begin{thebibliography}{10}

\bibitem{Planck:2018jri}
{\bf Planck} Collaboration, Y.~Akrami {\em et al.}, ``{Planck 2018 results. X.
  Constraints on inflation},''
  \href{http://dx.doi.org/10.1051/0004-6361/201833887}{{\em Astron. Astrophys.}
  {\bf 641} (2020)  A10}, \href{http://arxiv.org/abs/1807.06211}{{\tt
  arXiv:1807.06211 [astro-ph.CO]}}.

\bibitem{BICEP:2021xfz}
{\bf BICEP, Keck} Collaboration, P.~A.~R. Ade {\em et al.}, ``{Improved
  Constraints on Primordial Gravitational Waves using Planck, WMAP, and
  BICEP/Keck Observations through the 2018 Observing Season},''
  \href{http://dx.doi.org/10.1103/PhysRevLett.127.151301}{{\em Phys. Rev.
  Lett.} {\bf 127} (2021) no.~15, 151301},
  \href{http://arxiv.org/abs/2110.00483}{{\tt arXiv:2110.00483 [astro-ph.CO]}}.

\bibitem{Chen:2009zp}
X.~Chen and Y.~Wang, ``{Quasi-Single Field Inflation and Non-Gaussianities},''
  \href{http://dx.doi.org/10.1088/1475-7516/2010/04/027}{{\em JCAP} {\bf 1004}
  (2010)  027},
\href{http://arxiv.org/abs/0911.3380}{{\tt arXiv:0911.3380 [hep-th]}}.

\bibitem{Noumi:2012vr}
T.~Noumi, M.~Yamaguchi, and D.~Yokoyama, ``{Effective field theory approach to
  quasi-single field inflation and effects of heavy fields},''
  \href{http://dx.doi.org/10.1007/JHEP06(2013)051}{{\em JHEP} {\bf 06} (2013)
  051}, \href{http://arxiv.org/abs/1211.1624}{{\tt arXiv:1211.1624 [hep-th]}}.

\bibitem{Arkani-Hamed:2015bza}
N.~Arkani-Hamed and J.~Maldacena, ``{Cosmological Collider Physics},''
\href{http://arxiv.org/abs/1503.08043}{{\tt arXiv:1503.08043 [hep-th]}}.

\bibitem{Chen:2009we}
X.~Chen and Y.~Wang, ``{Large non-Gaussianities with Intermediate Shapes from
  Quasi-Single Field Inflation},''
  \href{http://dx.doi.org/10.1103/PhysRevD.81.063511}{{\em Phys. Rev. D} {\bf
  81} (2010)  063511}, \href{http://arxiv.org/abs/0909.0496}{{\tt
  arXiv:0909.0496 [astro-ph.CO]}}.

\bibitem{Baumann:2011nk}
D.~Baumann and D.~Green, ``{Signatures of Supersymmetry from the Early
  Universe},'' \href{http://dx.doi.org/10.1103/PhysRevD.85.103520}{{\em Phys.
  Rev.} {\bf D85} (2012)  103520},
\href{http://arxiv.org/abs/1109.0292}{{\tt arXiv:1109.0292 [hep-th]}}.

\bibitem{Chen:2015lza}
X.~Chen, M.~H. Namjoo, and Y.~Wang, ``{Quantum Primordial Standard Clocks},''
  \href{http://dx.doi.org/10.1088/1475-7516/2016/02/013}{{\em JCAP} {\bf 1602}
  (2016) no.~02, 013},
\href{http://arxiv.org/abs/1509.03930}{{\tt arXiv:1509.03930 [astro-ph.CO]}}.

\bibitem{Lee:2016vti}
H.~Lee, D.~Baumann, and G.~L. Pimentel, ``{Non-Gaussianity as a Particle
  Detector},'' \href{http://dx.doi.org/10.1007/JHEP12(2016)040}{{\em JHEP} {\bf
  12} (2016)  040},
\href{http://arxiv.org/abs/1607.03735}{{\tt arXiv:1607.03735 [hep-th]}}.

\bibitem{Qin:2022lva}
Z.~Qin and Z.-Z. Xianyu, ``{Phase information in cosmological collider
  signals},'' \href{http://dx.doi.org/10.1007/JHEP10(2022)192}{{\em JHEP} {\bf
  10} (2022)  192}, \href{http://arxiv.org/abs/2205.01692}{{\tt
  arXiv:2205.01692 [hep-th]}}.

\bibitem{Aoki:2020zbj}
S.~Aoki and M.~Yamaguchi, ``{Disentangling mass spectra of multiple fields in
  cosmological collider},''
  \href{http://dx.doi.org/10.1007/JHEP04(2021)127}{{\em JHEP} {\bf 04} (2021)
  127}, \href{http://arxiv.org/abs/2012.13667}{{\tt arXiv:2012.13667
  [hep-th]}}.

\bibitem{Chen:2016uwp}
X.~Chen, Y.~Wang, and Z.-Z. Xianyu, ``{Standard Model Background of the
  Cosmological Collider},''
  \href{http://dx.doi.org/10.1103/PhysRevLett.118.261302}{{\em Phys. Rev.
  Lett.} {\bf 118} (2017) no.~26, 261302},
\href{http://arxiv.org/abs/1610.06597}{{\tt arXiv:1610.06597 [hep-th]}}.

\bibitem{Kumar:2018jxz}
S.~Kumar and R.~Sundrum, ``{Seeing Higher-Dimensional Grand Unification In
  Primordial Non-Gaussianities},''
  \href{http://dx.doi.org/10.1007/JHEP04(2019)120}{{\em JHEP} {\bf 04} (2019)
  120},
\href{http://arxiv.org/abs/1811.11200}{{\tt arXiv:1811.11200 [hep-ph]}}.

\bibitem{Hook:2019zxa}
A.~Hook, J.~Huang, and D.~Racco, ``{Searches for other vacua. Part II. A new
  Higgstory at the cosmological collider},''
  \href{http://dx.doi.org/10.1007/JHEP01(2020)105}{{\em JHEP} {\bf 01} (2020)
  105}, \href{http://arxiv.org/abs/1907.10624}{{\tt arXiv:1907.10624
  [hep-ph]}}.

\bibitem{Lu:2019tjj}
S.~Lu, Y.~Wang, and Z.-Z. Xianyu, ``{A Cosmological Higgs Collider},''
  \href{http://dx.doi.org/10.1007/JHEP02(2020)011}{{\em JHEP} {\bf 02} (2020)
  011}, \href{http://arxiv.org/abs/1907.07390}{{\tt arXiv:1907.07390
  [hep-th]}}.

\bibitem{Kumar:2019ebj}
S.~Kumar and R.~Sundrum, ``{Cosmological Collider Physics and the Curvaton},''
  \href{http://dx.doi.org/10.1007/JHEP04(2020)077}{{\em JHEP} {\bf 04} (2020)
  077}, \href{http://arxiv.org/abs/1908.11378}{{\tt arXiv:1908.11378
  [hep-ph]}}.

\bibitem{Wang:2020ioa}
L.-T. Wang and Z.-Z. Xianyu, ``{Gauge Boson Signals at the Cosmological
  Collider},'' \href{http://dx.doi.org/10.1007/JHEP11(2020)082}{{\em JHEP} {\bf
  11} (2020)  082}, \href{http://arxiv.org/abs/2004.02887}{{\tt
  arXiv:2004.02887 [hep-ph]}}.

\bibitem{Cui:2021iie}
Y.~Cui and Z.-Z. Xianyu, ``{Probing Leptogenesis with the Cosmological
  Collider},'' \href{http://dx.doi.org/10.1103/PhysRevLett.129.111301}{{\em
  Phys. Rev. Lett.} {\bf 129} (2022) no.~11, 111301},
  \href{http://arxiv.org/abs/2112.10793}{{\tt arXiv:2112.10793 [hep-ph]}}.

\bibitem{Bodas:2024hih}
A.~Bodas, E.~Broadberry, and R.~Sundrum, ``{Grand unification at the
  cosmological collider with chemical potential},''
  \href{http://dx.doi.org/10.1007/JHEP01(2025)115}{{\em JHEP} {\bf 01} (2025)
  115}, \href{http://arxiv.org/abs/2409.07524}{{\tt arXiv:2409.07524
  [hep-ph]}}.

\bibitem{Sundrum:2026ghf}
R.~Sundrum and Z.~Xu, ``{Extra-dimensional Origins of Chemical Potentials at
  the Cosmological Collider},'' \href{http://arxiv.org/abs/2608.00158}{{\tt
  arXiv:2608.00158 [hep-ph]}}.

\bibitem{Cabass:2024wob}
G.~Cabass, O.~H.~E. Philcox, M.~M. Ivanov, K.~Akitsu, S.-F. Chen,
  M.~Simonovi\'c, and M.~Zaldarriaga, ``{BOSS Constraints on Massive Particles
  during Inflation: The Cosmological Collider in Action},''
  \href{http://arxiv.org/abs/2404.01894}{{\tt arXiv:2404.01894 [astro-ph.CO]}}.

\bibitem{Sohn:2024xzd}
W.~Sohn, D.-G. Wang, J.~R. Fergusson, and E.~P.~S. Shellard, ``{Searching for
  Cosmological Collider in the Planck CMB Data},''
  \href{http://arxiv.org/abs/2404.07203}{{\tt arXiv:2404.07203 [astro-ph.CO]}}.

\bibitem{Suman:2025tpv}
P.~Suman, D.-G. Wang, W.~Sohn, J.~R. Fergusson, and E.~P.~S. Shellard,
  ``{Searching for Cosmological Collider in the Planck CMB Data II: collider
  templates and Modal analysis},'' \href{http://arxiv.org/abs/2512.22085}{{\tt
  arXiv:2512.22085 [astro-ph.CO]}}.

\bibitem{Suman:2025vuf}
P.~Suman, D.-G. Wang, W.~Sohn, J.~R. Fergusson, and E.~P.~S. Shellard, ``{How
  Significant are Cosmological Collider Signals in the Planck Data?},''
  \href{http://arxiv.org/abs/2511.17500}{{\tt arXiv:2511.17500 [astro-ph.CO]}}.

\bibitem{Kumar:2026ogn}
S.~Kumar, Q.~Lu, Z.-Z. Xianyu, and Y.~Zhang, ``{Cosmological Collider Searches
  beyond the Hubble Scale with Planck Data},''
  \href{http://arxiv.org/abs/2603.15728}{{\tt arXiv:2603.15728 [hep-ph]}}.

\bibitem{Kumar:2026dih}
S.~Kumar, Q.~Lu, Z.-Z. Xianyu, and Y.~Zhang, ``{Scalars at the Cosmological
  Collider: Full Shapes of Tree Diagrams and Bispectrum Searches using Planck
  Data},'' \href{http://arxiv.org/abs/2604.07434}{{\tt arXiv:2604.07434
  [hep-ph]}}.

\bibitem{Philcox:2026tjj}
O.~H.~E. Philcox, ``{Dissecting the Scalar Cosmological Collider with the
  Cosmic Microwave Background},'' \href{http://arxiv.org/abs/2607.18369}{{\tt
  arXiv:2607.18369 [astro-ph.CO]}}.

\bibitem{Green:2026yev}
D.~Green, J.~Han, and B.~Wallisch, ``{Extending the Cosmological Collider: New
  Scaling Regimes and Constraints from BOSS},''
  \href{http://arxiv.org/abs/2602.12232}{{\tt arXiv:2602.12232 [astro-ph.CO]}}.

\bibitem{Chen:2018xck}
X.~Chen, Y.~Wang, and Z.-Z. Xianyu, ``{Neutrino Signatures in Primordial
  Non-Gaussianities},'' \href{http://dx.doi.org/10.1007/JHEP09(2018)022}{{\em
  JHEP} {\bf 09} (2018)  022}, \href{http://arxiv.org/abs/1805.02656}{{\tt
  arXiv:1805.02656 [hep-ph]}}.

\bibitem{You:2026xoq}
J.~You, L.~Song, C.~Han, H.-J. He, X.~Chen, and Z.-Z. Xianyu, ``{Cosmological
  Collider Signatures from Right-Handed Neutrino Loop},''
  \href{http://arxiv.org/abs/2605.21419}{{\tt arXiv:2605.21419 [hep-ph]}}.

\bibitem{Chen:2016nrs}
X.~Chen, Y.~Wang, and Z.-Z. Xianyu, ``{Loop Corrections to Standard Model
  Fields in Inflation},'' \href{http://dx.doi.org/10.1007/JHEP08(2016)051}{{\em
  JHEP} {\bf 08} (2016)  051},
\href{http://arxiv.org/abs/1604.07841}{{\tt arXiv:1604.07841 [hep-th]}}.

\bibitem{Chen:2016hrz}
X.~Chen, Y.~Wang, and Z.-Z. Xianyu, ``{Standard Model Mass Spectrum in
  Inflationary Universe},''
  \href{http://dx.doi.org/10.1007/JHEP04(2017)058}{{\em JHEP} {\bf 04} (2017)
  058},
\href{http://arxiv.org/abs/1612.08122}{{\tt arXiv:1612.08122 [hep-th]}}.

\bibitem{Hook:2019vcn}
A.~Hook, J.~Huang, and D.~Racco, ``{Minimal signatures of the Standard Model in
  non-Gaussianities},''
  \href{http://dx.doi.org/10.1103/PhysRevD.101.023519}{{\em Phys. Rev. D} {\bf
  101} (2020) no.~2, 023519}, \href{http://arxiv.org/abs/1908.00019}{{\tt
  arXiv:1908.00019 [hep-ph]}}.

\bibitem{Kumar:2017ecc}
S.~Kumar and R.~Sundrum, ``{Heavy-Lifting of Gauge Theories By Cosmic
  Inflation},'' \href{http://dx.doi.org/10.1007/JHEP05(2018)011}{{\em JHEP}
  {\bf 05} (2018)  011},
\href{http://arxiv.org/abs/1711.03988}{{\tt arXiv:1711.03988 [hep-ph]}}.

\bibitem{Wang:2019gbi}
L.-T. Wang and Z.-Z. Xianyu, ``{In Search of Large Signals at the Cosmological
  Collider},'' \href{http://dx.doi.org/10.1007/JHEP02(2020)044}{{\em JHEP} {\bf
  02} (2020)  044},
\href{http://arxiv.org/abs/1910.12876}{{\tt arXiv:1910.12876 [hep-ph]}}.

\bibitem{Tong:2023krn}
X.~Tong, Y.~Wang, C.~Zhang, and Y.~Zhu, ``{BCS in the sky: signatures of
  inflationary fermion condensation},''
  \href{http://dx.doi.org/10.1088/1475-7516/2024/04/022}{{\em JCAP} {\bf 04}
  (2024)  022}, \href{http://arxiv.org/abs/2304.09428}{{\tt arXiv:2304.09428
  [hep-th]}}.

\bibitem{Aoki:2026olh}
S.~Aoki and A.~Strumia, ``{Cosmological collider signals of modular spontaneous
  CP breaking},'' \href{http://arxiv.org/abs/2604.05548}{{\tt arXiv:2604.05548
  [hep-ph]}}.

\bibitem{Pajer:2013fsa}
E.~Pajer and M.~Peloso, ``{A review of Axion Inflation in the era of Planck},''
  \href{http://dx.doi.org/10.1088/0264-9381/30/21/214002}{{\em Class. Quant.
  Grav.} {\bf 30} (2013)  214002},
\href{http://arxiv.org/abs/1305.3557}{{\tt arXiv:1305.3557 [hep-th]}}.

\bibitem{Silverstein:2008sg}
E.~Silverstein and A.~Westphal, ``{Monodromy in the CMB: Gravity Waves and
  String Inflation},'' \href{http://dx.doi.org/10.1103/PhysRevD.78.106003}{{\em
  Phys. Rev.} {\bf D78} (2008)  106003},
\href{http://arxiv.org/abs/0803.3085}{{\tt arXiv:0803.3085 [hep-th]}}.

\bibitem{McAllister:2008hb}
L.~McAllister, E.~Silverstein, and A.~Westphal, ``{Gravity Waves and Linear
  Inflation from Axion Monodromy},''
  \href{http://dx.doi.org/10.1103/PhysRevD.82.046003}{{\em Phys. Rev.} {\bf
  D82} (2010)  046003},
\href{http://arxiv.org/abs/0808.0706}{{\tt arXiv:0808.0706 [hep-th]}}.

\bibitem{Adshead:2018oaa}
P.~Adshead, L.~Pearce, M.~Peloso, M.~A. Roberts, and L.~Sorbo, ``{Phenomenology
  of fermion production during axion inflation},''
  \href{http://dx.doi.org/10.1088/1475-7516/2018/06/020}{{\em JCAP} {\bf 06}
  (2018)  020}, \href{http://arxiv.org/abs/1803.04501}{{\tt arXiv:1803.04501
  [astro-ph.CO]}}.

\bibitem{Arkani-Hamed:2018kmz}
N.~Arkani-Hamed, D.~Baumann, H.~Lee, and G.~L. Pimentel, ``{The Cosmological
  Bootstrap: Inflationary Correlators from Symmetries and Singularities},''
  \href{http://dx.doi.org/10.1007/JHEP04(2020)105}{{\em JHEP} {\bf 04} (2020)
  105}, \href{http://arxiv.org/abs/1811.00024}{{\tt arXiv:1811.00024
  [hep-th]}}.

\bibitem{Wang:2021qez}
L.-T. Wang, Z.-Z. Xianyu, and Y.-M. Zhong, ``{Precision calculation of
  inflation correlators at one loop},''
  \href{http://dx.doi.org/10.1007/JHEP02(2022)085}{{\em JHEP} {\bf 02} (2022)
  085}, \href{http://arxiv.org/abs/2109.14635}{{\tt arXiv:2109.14635
  [hep-ph]}}.

\bibitem{Qin:2022fbv}
Z.~Qin and Z.-Z. Xianyu, ``{Helical inflation correlators: partial
  Mellin-Barnes and bootstrap equations},''
  \href{http://dx.doi.org/10.1007/JHEP04(2023)059}{{\em JHEP} {\bf 04} (2023)
  059}, \href{http://arxiv.org/abs/2208.13790}{{\tt arXiv:2208.13790
  [hep-th]}}.

\bibitem{Xianyu:2022jwk}
Z.-Z. Xianyu and H.~Zhang, ``{Bootstrapping one-loop inflation correlators with
  the spectral decomposition},''
  \href{http://dx.doi.org/10.1007/JHEP04(2023)103}{{\em JHEP} {\bf 04} (2023)
  103}, \href{http://arxiv.org/abs/2211.03810}{{\tt arXiv:2211.03810
  [hep-th]}}.

\bibitem{Liu:2024str}
H.~Liu and Z.-Z. Xianyu, ``{Massive Inflationary Amplitudes: Differential
  Equations and Complete Solutions for General Trees},''
  \href{http://arxiv.org/abs/2412.07843}{{\tt arXiv:2412.07843 [hep-th]}}.

\bibitem{Liu:2026jzn}
H.~Liu, Z.~Qin, J.~Wu, Z.-Z. Xianyu, and H.~Zhang, ``{On-Shell Bootstrap of
  Loop Inflation Correlators with Spectral Dispersion},''
  \href{http://arxiv.org/abs/2606.02686}{{\tt arXiv:2606.02686 [hep-th]}}.

\bibitem{Borinsky:2026roj}
M.~Borinsky, A.~Herderschee, and Q.~Lu, ``{On the Numerical Integration of
  One-Loop Cosmological Collider Signals},''
  \href{http://arxiv.org/abs/2609.10673}{{\tt arXiv:2609.10673 [hep-ph]}}.

\bibitem{Qin:2026yuo}
Z.~Qin and Z.-Z. Xianyu, ``{Cosmological Collider Signals From a Triangle
  Loop},'' \href{http://arxiv.org/abs/2609.09288}{{\tt arXiv:2609.09288
  [hep-th]}}.

\bibitem{Aoki:2026vbc}
S.~Aoki, Z.~Qin, M.~Yamaguchi, and Y.~Zhu, ``{Fermionic Bubble Loop in
  Cosmological Collider Revisited: Exact signals from spectral and
  Mellin-Barnes methods},'' \href{http://arxiv.org/abs/2605.28054}{{\tt
  arXiv:2605.28054 [hep-th]}}.

\bibitem{Han:2026dns}
C.~Han, Z.~Lei, Z.~Qin, and W.~Yin, ``{Cosmological Collider Signals from
  Fermion Bubble Loops with a Chemical Potential},''
  \href{http://arxiv.org/abs/2611.20919}{{\tt arXiv:2611.20919 [hep-ph]}}.

\bibitem{Song:2026zfo}
L.~Song, J.~You, M.~Cheng, H.-J. He, and X.~Chen, ``{Complete Cosmological
  Collider Signatures from Right-handed Neutrino Loops},''
  \href{http://arxiv.org/abs/2611.23220}{{\tt arXiv:2611.23220 [hep-ph]}}.

\bibitem{McCune:2026vqb}
A.~McCune, ``{Massive de Sitter Correlators as Finite Mellin-Barnes
  Integrals},'' \href{http://arxiv.org/abs/2610.10921}{{\tt arXiv:2610.10921
  [hep-th]}}.

\bibitem{McCune:2026mem}
A.~McCune, ``{Massive de Sitter correlators at one loop},''
  \href{http://arxiv.org/abs/2611.31214}{{\tt arXiv:2611.31214 [hep-th]}}.

\bibitem{Adshead:2015kza}
P.~Adshead and E.~I. Sfakianakis, ``{Fermion production during and after axion
  inflation},'' \href{http://dx.doi.org/10.1088/1475-7516/2015/11/021}{{\em
  JCAP} {\bf 11} (2015)  021}, \href{http://arxiv.org/abs/1508.00891}{{\tt
  arXiv:1508.00891 [hep-ph]}}.

\bibitem{Sou:2021juh}
C.~M. Sou, X.~Tong, and Y.~Wang, ``{Chemical-potential-assisted particle
  production in FRW spacetimes},''
  \href{http://dx.doi.org/10.1007/JHEP06(2021)129}{{\em JHEP} {\bf 06} (2021)
  129}, \href{http://arxiv.org/abs/2104.08772}{{\tt arXiv:2104.08772
  [hep-th]}}.

\bibitem{Chen:2017ryl}
X.~Chen, Y.~Wang, and Z.-Z. Xianyu, ``{Schwinger-Keldysh Diagrammatics for
  Primordial Perturbations},''
  \href{http://dx.doi.org/10.1088/1475-7516/2017/12/006}{{\em JCAP} {\bf 1712}
  (2017) no.~12, 006},
\href{http://arxiv.org/abs/1703.10166}{{\tt arXiv:1703.10166 [hep-th]}}.

\bibitem{Weinberg:2005vy}
S.~Weinberg, ``{Quantum contributions to cosmological correlations},''
  \href{http://dx.doi.org/10.1103/PhysRevD.72.043514}{{\em Phys. Rev. D} {\bf
  72} (2005)  043514}, \href{http://arxiv.org/abs/hep-th/0506236}{{\tt
  arXiv:hep-th/0506236}}.

\bibitem{Fergusson:2008ra}
J.~R. Fergusson and E.~P.~S. Shellard, ``{The shape of primordial
  non-Gaussianity and the CMB bispectrum},''
  \href{http://dx.doi.org/10.1103/PhysRevD.80.043510}{{\em Phys. Rev. D} {\bf
  80} (2009)  043510}, \href{http://arxiv.org/abs/0812.3413}{{\tt
  arXiv:0812.3413 [astro-ph]}}.

\bibitem{Planck:2019kim}
{\bf Planck} Collaboration, Y.~Akrami {\em et al.}, ``{Planck 2018 results. IX.
  Constraints on primordial non-Gaussianity},''
  \href{http://dx.doi.org/10.1051/0004-6361/201935891}{{\em Astron. Astrophys.}
  {\bf 641} (2020)  A9}, \href{http://arxiv.org/abs/1905.05697}{{\tt
  arXiv:1905.05697 [astro-ph.CO]}}.

\bibitem{Babich:2004gb}
D.~Babich, P.~Creminelli, and M.~Zaldarriaga, ``{The Shape of
  non-Gaussianities},''
  \href{http://dx.doi.org/10.1088/1475-7516/2004/08/009}{{\em JCAP} {\bf 08}
  (2004)  009}, \href{http://arxiv.org/abs/astro-ph/0405356}{{\tt
  arXiv:astro-ph/0405356}}.

\bibitem{Tong:2021wai}
X.~Tong, Y.~Wang, and Y.~Zhu, ``{Cutting rule for cosmological collider
  signals: a bulk evolution perspective},''
  \href{http://dx.doi.org/10.1007/JHEP03(2022)181}{{\em JHEP} {\bf 03} (2022)
  181}, \href{http://arxiv.org/abs/2112.03448}{{\tt arXiv:2112.03448
  [hep-th]}}.

\bibitem{Qin:2023bjk}
Z.~Qin and Z.-Z. Xianyu, ``{Inflation correlators at the one-loop order:
  nonanalyticity, factorization, cutting rule, and OPE},''
  \href{http://dx.doi.org/10.1007/JHEP09(2023)116}{{\em JHEP} {\bf 09} (2023)
  116}, \href{http://arxiv.org/abs/2304.13295}{{\tt arXiv:2304.13295
  [hep-th]}}.

\bibitem{Qin:2023nhv}
Z.~Qin and Z.-Z. Xianyu, ``{Nonanalyticity and on-shell factorization of
  inflation correlators at all loop orders},''
  \href{http://dx.doi.org/10.1007/JHEP01(2024)168}{{\em JHEP} {\bf 01} (2024)
  168}, \href{http://arxiv.org/abs/2308.14802}{{\tt arXiv:2308.14802
  [hep-th]}}.

\bibitem{Philcox:2026njr}
O.~H.~E. Philcox, ``{What Shape is the Inflationary Bispectrum?},''
  \href{http://arxiv.org/abs/2603.17004}{{\tt arXiv:2603.17004 [astro-ph.CO]}}.

\bibitem{Sohn:2023fte}
W.~Sohn, J.~R. Fergusson, and E.~P.~S. Shellard, ``{High-resolution CMB
  bispectrum estimator with flexible modal bases},''
  \href{http://dx.doi.org/10.1103/PhysRevD.108.063504}{{\em Phys. Rev. D} {\bf
  108} (2023) no.~6, 063504}, \href{http://arxiv.org/abs/2305.14646}{{\tt
  arXiv:2305.14646 [astro-ph.CO]}}.

\bibitem{Meerburg:2019qqi}
P.~D. Meerburg {\em et al.}, ``{Primordial Non-Gaussianity},'' {\em Bull. Am.
  Astron. Soc.} {\bf 51} (2019) no.~3, 107,
  \href{http://arxiv.org/abs/1903.04409}{{\tt arXiv:1903.04409 [astro-ph.CO]}}.

\bibitem{SPHEREx:2014bgr}
{\bf SPHEREx} Collaboration, O.~Dor{\'e} {\em et al.}, ``{Cosmology with the
  SPHEREX All-Sky Spectral Survey},''
  \href{http://arxiv.org/abs/1412.4872}{{\tt arXiv:1412.4872 [astro-ph.CO]}}.

\bibitem{Euclid:2024yrr}
{\bf Euclid} Collaboration, Y.~Mellier {\em et al.}, ``{Euclid - I. Overview of
  the Euclid mission},''
  \href{http://dx.doi.org/10.1051/0004-6361/202450810}{{\em Astron. Astrophys.}
  {\bf 697} (2025)  A1}, \href{http://arxiv.org/abs/2405.13491}{{\tt
  arXiv:2405.13491 [astro-ph.CO]}}.

\bibitem{Spergel:2015sza}
D.~Spergel {\em et al.}, ``{Wide-Field InfrarRed Survey Telescope-Astrophysics
  Focused Telescope Assets WFIRST-AFTA 2015 Report},''
  \href{http://arxiv.org/abs/1503.03757}{{\tt arXiv:1503.03757 [astro-ph.IM]}}.

\bibitem{Meerburg:2016zdz}
P.~D. Meerburg, M.~M{\"u}nchmeyer, J.~B. Mu{\~n}oz, and X.~Chen, ``{Prospects
  for Cosmological Collider Physics},''
  \href{http://dx.doi.org/10.1088/1475-7516/2017/03/050}{{\em JCAP} {\bf 1703}
  (2017) no.~03, 050},
\href{http://arxiv.org/abs/1610.06559}{{\tt arXiv:1610.06559 [astro-ph.CO]}}.

\bibitem{Goldstein:2024bky}
S.~Goldstein, O.~H.~E. Philcox, J.~C. Hill, and L.~Hui, ``{Massive-ish
  Particles from Small-ish Scales: Non-Perturbative Techniques for Cosmological
  Collider Physics from Large-Scale Structure Surveys},''
  \href{http://arxiv.org/abs/2407.08731}{{\tt arXiv:2407.08731 [astro-ph.CO]}}.

\bibitem{HairerNorsettWanner1993}
E.~Hairer, S.~P. N{\o}rsett, and G.~Wanner,
  \href{http://dx.doi.org/10.1007/978-3-540-78862-1}{{\em {Solving Ordinary
  Differential Equations I: Nonstiff Problems}}}, vol.~8 of {\em Springer
  Series in Computational Mathematics}.
\newblock Springer, Berlin, Heidelberg, 2nd~ed., 1993.

\bibitem{HairerWanner1996}
E.~Hairer and G.~Wanner,
  \href{http://dx.doi.org/10.1007/978-3-642-05221-7}{{\em {Solving Ordinary
  Differential Equations II: Stiff and Differential-Algebraic Problems}}},
  vol.~14 of {\em Springer Series in Computational Mathematics}.
\newblock Springer, Berlin, Heidelberg, 2nd~ed., 1996.

\bibitem{Filon1930}
L.~N.~G. Filon, ``{On a Quadrature Formula for Trigonometric Integrals},''
  \href{http://dx.doi.org/10.1017/S0370164600026262}{{\em Proceedings of the
  Royal Society of Edinburgh} {\bf 49} (1930)  38--47}.

\bibitem{Patterson1968}
T.~N.~L. Patterson, ``{The optimum addition of points to quadrature
  formulae},'' \href{http://dx.doi.org/10.1090/S0025-5718-68-99866-9}{{\em
  Mathematics of Computation} {\bf 22} (1968) no.~104, 847--856}.

\end{thebibliography}\endgroup

\onecolumngrid
\begin{center}
    \textbf{End Matter}
\end{center}
\twocolumngrid
\noindent\textbf{\textit{Schwinger--Keldysh rules.---}} 
We start from the time integral (\ref{eq_sk}).
As shown in Fig.~\ref{fig_triangle}, the momenta of internal fermion lines are ${\bm p}_1={\bm q}$, ${\bm p}_2={\bm q}+{\bm k}_2$, and ${\bm p}_3={\bm q}-{\bm k}_1$, and vertex $i$ joins lines $i-1$ and $i$ (index $0\equiv3$). Then, in (\ref{eq_sk}), the fermion bulk propagators $S_{i-1,i}=S_{\aa_{i-1}\aa_i}(\bm p_{i-1};\tau_{i-1},\tau_i)$ are built from the two Wightman function $S_>$ and $S_<$: 
\begin{align}
 S_{-+}&=S_>,\qquad S_{+-}=S_<,\n\\
 S_{++}&=\theta(\tau-\tau')S_>+\theta(\tau'-\tau)S_<,\n\\
 S_{--}&=\theta(\tau-\tau')S_<+\theta(\tau'-\tau)S_>.
 \label{eq_em_prop}
\end{align} 
Here $\theta$ is the step function, all $S$ with unspecified arguments are understood to be $S(\bm p;\tau,\tau')$, and $S_\gtrless$ consists of fermion modes defined around \eqref{eq_whittaker}:
\begin{align}
 S_>({\bm p};\tau,\tau')&=\sum_h U_h({\bm p},\tau)U_h^\dagger({\bm p},\tau'),\n\\
 S_<({\bm p};\tau,\tau')&=-\sum_h V_h({\bm p},\tau)V_h^\dagger({\bm p},\tau').
 \label{eq_em_wightman}
\end{align}

\smallskip
\noindent\textbf{\textit{Wick rotation and fermion modes.---}}
To make the integrals in (\ref{eq_sk}) exponentially convergent at early times, we deform each SK branch $\aa=\pm$ onto the contour rotated by the angle $\varphi$ from the real time axis (not to be confused with the inflaton fluctuation $\varphi$):
\begin{align}
 \tau_\aa(w)=-e^{-\ii\aa\varphi}w,\qquad w>0,\qquad 0<\varphi<\frac{\pi}{2}.
 \label{eq_em_contour}
\end{align} 
On the rotated contour, the conjugate of any mode $f_h(-p\tau_\aa)$, where $f_h=u_h,v_h$, should be treated as $[f_h(-p\tau_{\aa}^*)]^*=[f_h(-p\tau_{-\aa})]^*$, rather than $[f_h(-p\tau_{\aa})]^*$. 
Since the early-time exponentials of individual modes can fall outside the floating-point range, we factor them out, $f_h(e^{-\ii\aa\varphi}pw)=\exp({\ii e^{-\ii\aa\varphi}pw})\wt f_{h,\aa}(pw)$, and combine all exponentials analytically at each vertex to get moderate exponents. 
We then prepare the rescaled fermion modes $\wt f_{h,\aa}$ through: 
late-time expansion at small arguments; early-time asymptotic expansion at large arguments; solving the equation of motion in the intermediate region by an eighth-order Runge-Kutta method ~\cite{HairerNorsettWanner1993}. 

\smallskip
\noindent\textbf{\textit{Spinor reduction.---}}
For each specified time ordering $r$ with $\aa_1=+$, \eqref{eq_em_prop} fixes every internal line $i$ to $S_>$ with $\ep_i=+1$ or $S_<$ with $\ep_i=-1$ from the minus sign in \eqref{eq_em_wightman}. 
Using the identity $\tr(XY^\dagger)=Y^\dagger X$, the Dirac trace in (\ref{eq_sk}) is then split into three scalars $U_{h_{i-1}}^\dagger\Gamma_{\aa_i}U_{h_i}$ (with $U\to V$ on any $S_<$ line) for fixed helicities ${\bm h}=(h_1,h_2,h_3)$. 
The ${\bm\sigma}\cdot{\bm k}_i$ inside $\Gamma_{\aa_i}$ can be pulled out of spinors $\xi_{h_{i-1}}^\dagger{\bm{\sigma}}\cdot{\bm{k}}_i\xi_{h_i}=(h_i p_i-h_{i-1}p_{i-1})\xi_{h_{i-1}}^\dagger\xi_{h_i}$. We can therefore define the radial vertex $\mc V_i(w_i)$ for contraction at each vertex, with leading exponentials of all modes factored out: 
\begin{align}
 &U_{h_{i-1}}^\dagger({\bm p}_{i-1},\tau_i)\Gamma_{\aa_i}({\bm k}_i,\tau_i)U_{h_i}({\bm p}_i,\tau_i)\n\\
 &\qquad=\ii(\xi_{h_{i-1}}^\dagger\xi_{h_i})\,e^{\be_i w_i}\mc V_i(w_i),\n\\
 &\be_i=\ii\aa_ie^{-\ii\aa_i\varphi}\big[-k_i+\aa_i(\ep_i p_i-\ep_{i-1}p_{i-1})\big].
 \label{eq_em_rates}
\end{align}
Multiplying all three $\xi_{h_{i-1}}^\dagger\xi_{h_i}$ yields an angular factor whose imaginary part ($\propto\widehat{\bm p}_1\cdot(\widehat{\bm p}_2\times\widehat{\bm p}_3)$) is odd under the loop-momentum reflection ${\bm q}\to{\bm q}^R$ through the plane spanned by ${\bm k}_i$ and thus vanishes under the loop integral, leaving the real part $\Omega_{\bm h}=\frac14(1+\sum_{i<j}h_ih_j\widehat{\bm p}_i\cdot\widehat{\bm p}_j)$, which is only a function of the $k_i$ and $p_i$, times $\prod_{i=1}^3 e^{\be_i w_i}\mc V_i(w_i)$. 
We further define the averaged integral $\overline{\mc T}({\bm{q}})\equiv\frac{\mc T({\bm{q}})+\mc T({\bm{q}}^{\,R})}{2}$, which contains only the real angular factor $\Omega_{\bm h}$ and provides half of the same loop integral as $\mc T$ from each side of the plane: 
\begin{align}
 \overline{\mc T}&=-4\Im\sum_{r=1}^{12}\sum_{\bm h}(-1)^{N_-^{(r)}}\Omega_{\bm h}\prod_{i=1}^3\big(\ii\aa_ie^{-\ii\aa_i\varphi}\big)\mc J_{r,\bm h},\n\\
 \mc J_{r,\bm h}&=\int_r\!\di w_1\di w_2\di w_3\prod_{i=1}^3e^{\be_i w_i}\mc V_i(w_i).
 \label{eq_em_kernel}
\end{align} 
Here $-4\Im$ comes from the three factors $\ii$ of \eqref{eq_em_rates} and the $-2$ of (\ref{eq_sk}), after adding conjugate branches with $\aa_1=-$; 
$N_-^{(r)}$ counts the minus signs from $S_<$ (see the second line of \eqref{eq_em_wightman}); other factors in front of $\mc J_{r,\bm h}$ come from the SK factors $\ii\aa_i$ and the Jacobians $-\di\tau_i/\di w_i=e^{-\ii\aa_i\varphi}$. 

\smallskip
\noindent\textbf{\textit{Time integrals.---}} For a fully nested time ordering $0<w_A<w_B<w_C$ (namely $\tau_C<\tau_B<\tau_A<0$), with $(A,B,C)$ any permutation of $(1,2,3)$, $\mc J_{r,\bm h}=I_{ABC}(\infty)$ in terms of the following integrals 
\begin{align}
 I_A(w)&=\int_0^w\!\di w'\,e^{\be_A w'}\mc V_A(w'),\n\\
 I_{AB}(w)&=\int_0^w\!\di w'\,e^{\be_B w'}\mc V_B(w')I_A(w'),\n\\
 I_{ABC}(w)&=\int_0^w\!\di w'\,e^{\be_C w'}\mc V_C(w')I_{AB}(w').
 \label{eq_em_primitives}
\end{align} 
We further define $\wh I_A=e^{-s_1w}I_A$ and $\wh I_{AB}=e^{-s_2w}I_{AB}$, with $s_1=\be_A$ if $\Re\be_A>0$ and $s_2=\be_B+s_1$ if $\Re(\be_B+s_1)>0$ (zero otherwise), to keep them bounded. Then these iterated integrals satisfy the following differential equations: 
\begin{align}
 \frac{\di\wh I_A}{\di w}&=-s_1\wh I_A+e^{(\be_A-s_1)w}\mc V_A(w),\n\\
 \frac{\di\wh I_{AB}}{\di w}&=-s_2\wh I_{AB}+e^{(\be_B+s_1-s_2)w}\mc V_B(w)\wh I_A,\n\\
 \frac{\di I_{ABC}}{\di w}&=e^{(\be_C+s_2)w}\mc V_C(w)\wh I_{AB}.
 \label{eq_em_ode}
\end{align} 
We initialize \eqref{eq_em_ode} at $w_0\sim\order{1/\max\{p_i\}}$ by integrating the late-time power series analytically over $(0,w_0)$ in \eqref{eq_em_primitives}, and evolve numerically to early times via the Radau IIA method \cite{HairerWanner1996}, together with a Filon method \cite{Filon1930} for large chemical potential. 
For a mixed-branch ordering with $A,B$ on the same SK branch ($0<w_A<w_B$) and $C$ on the opposite branch ($w_C>0$ independent), the integral factorizes into $\mc J_{r,\bm h}=I_{AB}(\infty)I_C(\infty)$ where $I_C(w)=\int_0^w\!\di w'\,e^{\be_C w'}\mc V_C(w')$, and similar differential equations can be constructed and solved. 

\begin{figure}[!t]
 \centering
 \includegraphics[width=0.94\columnwidth]{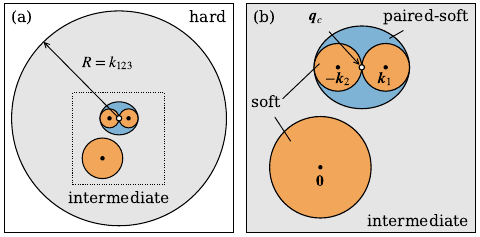}
 \caption{(a) Cross-section of the loop-momentum regions in the plane spanned by ${\bm k}_i$, for $(k_1,k_2,k_3)=(1,0.85,0.4)$: (i)~soft balls (orange), (ii)~paired-soft region (blue), (iii)~intermediate region ($R<k_{123}$, gray) and (iv)~hard region ($R\ge k_{123}$). (b)~Enlargement of the dotted square in (a).}
 \label{fig_em_regions}
\end{figure}

\smallskip
\noindent\textbf{\textit{Loop integration.---}} We briefly summarize the strategies for the loop integral, which will be further elaborated in a companion paper.
The loop integrand $\overline{\mc T}({\bm q})$ oscillates in $\log p_i$. Near each soft point ${\bm p}_i={\bm 0}$, i.e., ${\bm q}={\bm 0},-{\bm k}_2,{\bm k}_1$, the late-time modes of line $i$ could give $p_i^{\pm2\ii\mu}$, which oscillate infinitely fast as $p_i\to0$; we take $k_3\le k_2\le k_1=1$, so the soft points $\bm q=-{\bm k}_2$ and ${\bm k}_1$ are only $k_3$ apart, and the two lines can become soft together in a squeezed configuration ($k_3\ll k_2\simeq k_1\simeq1$); elsewhere the phases $2\mu\log p_i$ still vary rapidly at large $\mu$. We divide ${\bm q}$-space into four regions (Fig.~\ref{fig_em_regions}) with coordinates adapted to the behavior of the integrand, using ${\bm q}_c=({\bm k}_1-{\bm k}_2)/2$, $R=|{\bm q}-{\bm q}_c|$ and $k_{123}=k_1+k_2+k_3$. 

In each region, one coordinate $s$ such as the radial direction carries the oscillations, along which we use a generalized Filon method~\cite{Filon1930} converting the integral into a weighted sum, $\int\!\di s\,\mc I(s)\simeq\sum_jb_j\mc I(s_j)$: The integrand with Jacobian, $\mc I(s)$, is modeled by a sum of oscillatory or logarithmic \emph{carriers} $\Phi(s)$ times Legendre polynomials $P_n(s)$, and the weights $b_j$ integrate each term exactly, 
\begin{align}
 \sum_jb_j\,\Phi(s_j)P_n(s_j)=\int\!\di s\,\Phi(s)P_n(s).
 \label{eq_em_quad}
\end{align} 
The nodes $s_j$ are picked from dense candidates so that \eqref{eq_em_quad} is well conditioned, and the error is estimated by changing the number of Legendre polynomials. The other two coordinates are integrated with standard methods such as the Gauss--Patterson scheme~\cite{Patterson1968}. 
All integrations are refined adaptively until the total estimated error is below $1\%$ of the result. 

\emph{(i) Soft}: the union of the three non-overlapping balls $p_1<k_2/2$, $p_2<k_3/2$, and $p_3<k_3/2$, with the latter two touching at ${\bm q}_c$. In spherical coordinates about each center, we integrate the angles first, then $p_i$ with carriers $p_i^{\pm2\ii\mu}$ or 1, for which the right-hand sides of \eqref{eq_em_quad} are closed-form Mellin moments $m_n=\int_0^1\!\di s\,s^aP_n(2s-1)={(-1)^n(-a)_n}/{(a+1)_{n+1}}$ with $s=2p_1/k_2$ or $2p_{2,3}/k_3$ and $a=2$ or $2\pm2\ii\mu$, the $2$ coming from the Jacobian, and $(x)_n=\Gamma(x+n)/\Gamma(x)$ the Pochhammer symbol. 
In the touching balls, the polar angle is replaced by another variable $y$, in which the phase $2\mu\log p_>$ of the other soft line varies linearly: $\log p_>=(1-y)\log p_>^-+y\log p_>^+$, where $p_<$ and $p_>$ are the smaller and larger of $p_2,p_3$, and $p_>^\pm=k_3\pm p_<$ are the extreme values of $p_>$ at fixed $p_<$.

\emph{(ii) Paired-soft} (only for $k_3\le1/2$): the ellipsoid $p_2+p_3<2u_0$ with $u_0=\max(0.3,k_3)$, outside the touching balls. The coordinates are $s=p_<$, $y$ as in (i) with $p_>^-=p_<$ and $p_>^+=\min(p_<+k_3,2u_0-p_<)$, and the azimuth about the line through the two centers. Along $s$ the phases of all three lines vary, so the carriers are $\exp(2\ii\mu\sum_j\sigma_jL_j)$, $\sigma_j\in\{-1,0,1\}$, with $L_j=\log[p_j/(\bar k_j+p_j)]$, which equals $\log p_j$ up to a constant at small $p_j$, and $\bar k_j=(k_{123}-k_{j-1})/2$.

\emph{(iii) Intermediate}: the rest of $R<k_{123}$. The coordinates are spherical about ${\bm q}_c$, with $s=R$ and the polar axis pointing to ${\bm 0}$, and the carriers are those of (ii) and $t\log t$ with $t=\bar E/(\bar E+R)$, $\bar E=(\bar k_2+\bar k_3)/2$. Rays with polar angle below $\vartheta_*=\arcsin[k_2/(2|{\bm q}_c|)]$ cross the ball $p_1<k_2/2$, and the segment inside it is excluded. 

\emph{(iv) Hard}: $R\ge k_{123}$, with $s=k_{123}/R\in(0,1]$ and the angles of (iii). The angles are integrated first, and the remaining integral over $s$ uses two kinds of carriers. 
Since all $p_j\simeq R$, we take all $L_j=\log[R/(R+k_{123}/2)]=-\log(1+s/2)$, which reduces the carriers of (ii) to $(1+s/2)^{-2\ii\nu\mu}$ with $\nu=\sigma_1+\sigma_2+\sigma_3$. The angle-integrated $\overline{\mc T}$ falls off as $R^{-5}$ times a linear function of $\log R$, so the integrand in $s$ contains $s\log s$, which we include as a separate carrier besides the $(1+s/2)^{-2\ii\nu\mu}$.

\end{document}